\documentclass[%
 reprint,
superscriptaddress,
 amsmath,amssymb,
 aps,
prb,
floatfix,
]{revtex4-2}

\usepackage{graphicx}
\usepackage{dcolumn}
\usepackage{bm}
\usepackage{hyperref}
\usepackage{booktabs}
\usepackage[table]{xcolor}
\usepackage[normalem]{ulem} 
\usepackage{xcolor} 

\begin{document}

\preprint{APS/123-QED}

\title{Inverse magnetocaloric effect in spin-1 Heisenberg antiferromagnetic chains for high magnetic field and ultra-low temperature refrigeration}%

\author{Anguie Gonzalez Duque}
\thanks{These authors contributed equally to this work.}
\affiliation{%
 Department of Physics, University of Florida, Gainesville, Florida 32611, USA
}
\author{Alexander M. Donald}
\thanks{These authors contributed equally to this work.}
\affiliation{%
 Department of Physics, University of Florida, Gainesville, Florida 32611, USA
}
\affiliation{
 National High Magnetic Field Laboratory High B/T Facility, University of Florida, Gainesville, Florida 32611, USA
}

\author{Sangyun~Lee}
\affiliation{%
 Department of Physics, University of Florida, Gainesville, Florida 32611, USA
}
\affiliation{
 National High Magnetic Field Laboratory High B/T Facility, University of Florida, Gainesville, Florida 32611, USA
}

\author{Shuyi Li}
\affiliation{%
 Department of Physics, University of Florida, Gainesville, Florida 32611, USA
}

\author{Rasul Gazizulin}
\email{r.gazizulin@ufl.edu}
\affiliation{%
 Department of Physics, University of Florida, Gainesville, Florida 32611, USA
}
\affiliation{
 National High Magnetic Field Laboratory High B/T Facility, University of Florida, Gainesville, Florida 32611, USA
}

\author{Chunjing Jia}
 \email{cjia1@ufl.edu}
\affiliation{%
 Department of Physics, University of Florida, Gainesville, Florida 32611, USA
}

 \date{\today}%

\begin{abstract}

Correlated quantum magnets with field induced quantum phase transitions are attracting renewed interest as ultra-low temperature magnetic refrigerants. Here we present a numerical study of the inverse magnetocaloric effect in the spin-1 Heisenberg antiferromagnetic chains (HAFCs) with easy-plane single ion anisotropy $D$, covering a wide temperature range from $2$~K down to the sub-millikelvin regime. Using two complementary criteria, the isothermal entropy change and the adiabatic cooling factor, we map the magnetocaloric performance across the anisotropy ratio $D/J$ and find that both improve markedly with stronger easy-plane anisotropy, while dropping to their weakest at the field-free transition between the Haldane and large-$D$ phases. 
We evaluate both criteria over the coupling strength compatible with the existence of the inverse effect, and with those reported for realistic spin-1 chain compounds. This identifies the exchange couplings, anisotropies and critical fields over which such a refrigerant can be realized, providing quantitative guidance for the design of new quantum-critical magnetic refrigerants with enhanced performance compared to traditional linear-B/T coolants. Specifically, ultra-low temperatures below 10 mK are achieved in finite magnetic fields, significantly extending the available parameter space for quantum experiments.

\end{abstract}

\maketitle

\section{Introduction} \label{sec:Intro}


Driven by advances in quantum computing and low-dimensional electron devices, there has been growing interest in improving existing refrigeration platforms \cite{ZU2022103390, CHANG2023100054, klinger2025sub1kadiabatic, li2026newstrategyachievingmultiple}. Achieving ultra-low temperatures is essential both for extending qubit coherence times and for revealing fragile quantum phenomena in low-dimensional systems. Moreover, recent studies have shown the importance of combining ultra-low temperatures with high magnetic fields, as demonstarted by the observation of magnetic field enhanced superconducting phase in graphene-based device \cite{Nature-graphene}. 
Commercially available dilution refrigerators provide cooling down to $ \,\sim\, 10\,\mathrm{mK}$. Home-made adiabatic nuclear demagnetization stages are used to achieve low mK and even microkelvin temperatures in bulk materials. It is traditionally relied on weakly interacting nuclear spin systems \cite{Pobell2007}.

 More recently, correlated quantum magnets have emerged as promising alternatives because field-induced quantum phase transitions can produce large entropy variations near the critical field \cite{GGGsubstituted2026, Wolf2011, Gegenwart2016, CryoMCEReview2025}, and with them a pronounced magnetocaloric effect, the change in temperature upon varying the applied field. The discovery that quantum criticality can dramatically enhance this response \cite{Sachdev2011QPT} has motivated the search for new magnetic refrigerants \cite{doi:10.1126/science.1176627, sq69-y3j5, GMCE-dipolar-magnet,GMCE-supersolid, QSL-candidate, Magnetocalorics-Kitaev, Magnetocalorics-frustrated-magnet} exhibiting giant or inverse MCE, opening new opportunities for low-temperature cooling. However, the applicability of the quantum magnets to the refrigeration in the \textit{ultra-low temperature regime} has not been investigated so far. Here we present the numerical studies of the magnetocaloric properties for starting temperatures from $2$~K down to $160$~mK, reaching final temperatures below $1$~mK in finite magnetic fields.

One particularly attractive class of quantum magnets is the spin-1 Heisenberg antiferromagnetic chain due to the presence of the Haldane gap \cite{HaldaneGap.1, HaldaneGap.2}. The application of a magnetic field progressively closes this gap, driving a field-induced quantum phase transition accompanied by a large redistribution of low-energy excitations and entropy. In addition, single-ion anisotropy provides a microscopic tuning parameter that modifies the excitation spectrum and critical fields, making spin-1 chains an ideal model for exploring the interplay between quantum criticality and magnetocaloric properties.

Recent studies on the spin-1 chain compounds TMNIN and DTN have reported a pronounced inverse magnetocaloric effect \cite{iMCE-PhysRevResearch.3.033094}, identifying them as promising quantum refrigerants operating at moderate magnetic fields. To move beyond these two specific compounds, we systematically explore the finite-temperature thermodynamics of the spin-1 Heisenberg antiferromagnetic chain \cite{Haldane.a, Haldane.b, iMCE-PhysRevResearch.3.033094}, a model applicable to a broad class of quasi-one-dimensional quantum magnets, as a function of the anisotropy ratio $D/J$. Combining density matrix renormalization group (DMRG) and minimally entangled typical thermal states (METTS) calculations, we map the entropy, specific heat, critical fields, and adiabatic temperature changes across the phase diagram, revealing how the interplay between exchange coupling and single-ion anisotropy control the inverse magnetocaloric response. These results allow us to identify optimal parameter regimes and formulate microscopic guidelines for designing improved
quantum magnetic refrigerants.

Our calculations turn the spin-1 thermodynamic phase diagram into a quantitative design map for ultralow-temperature magnetic refrigeration. By scanning the $(D/J,J)$ parameter space, restricted to couplings a real compound can have and saturation fields a laboratory magnet can reach, we identify where both criteria are strongest: sufficiently strong easy-plane anisotropy, together with a weak exchange coupling, drives the final temperature into the sub-millikelvin range. These results go beyond the characterization of existing compounds by specifying the microscopic parameters a new material should realize, providing a concrete materials-search strategy for next-generation quantum-critical refrigerants.

\section{Results} \label{sec:Results}

\subsection{Model and Numerical Methods} \label{sec:Methods}

The spin-1 HAFC is described by the Hamiltonian

\begin{equation}
\label{eqn:Quantum_Spin-1_Hamiltonian}
H =
J\sum_{i=1}^{N-1}
\hat{\mathbf S}_i\cdot\hat{\mathbf S}_{i+1}
+
D\sum_{i=1}^{N}
(\hat S_i^z)^2
-
h\sum_{i=1}^{N}
\hat S_i^z,
\end{equation}
where $J$ is the antiferromagnetic exchange coupling, $D$ is the single-ion anisotropy, $h=g\mu_B B$ is the Zeeman energy associated with the applied magnetic field $B$, and $N$ is the number of sites in the chain.

Here we focus on the easy-plane single-ion anisotropy regime, $D\geq0$, which is relevant to known spin-1 chain compounds such as TMNIN and DTN~\cite{iMCE-PhysRevResearch.3.033094}. In this regime, the zero-field ground state is either the Haldane phase, which has a finite excitation gap $\Delta_0\simeq0.41J$ at $D=0$, or the large-$D$ phase, in which the ground state approaches a product of local $S_i^z=0$ states and the excitation gap grows with $D$. The two are separated by a quantum phase transition at $D_c/J\simeq 0.97$ \cite{HuNormandWangYu2011,TzengOnishiOkuboKao2017}. In the Haldane phase, open boundary conditions (OBC) give rise to effective spin-$1/2$ edge states \cite{PhysRevLett.59.799,Kennedy1990-cx}, resulting in a finite-size contribution to the low-temperature entropy that vanishes in the thermodynamic limit.

Studying the magnetocaloric response of these correlated spins requires an accurate determination of the entropy over a broad temperature range. To this end, we employ density matrix renormalization group (DMRG) in the low-temperature regime and the minimally entangled typical thermal states (METTS) method at higher temperatures. DMRG provides accurate access to the ground state as well as the low-energy excitations \cite{White1992DMRG,White1993DMRG}. All calculations use one-dimensional chain of $N=60$ sites with OBC. The resulting low-energy spectrum is used to construct the canonical partition function, from which the entropy and other thermodynamic quantities are obtained~\cite{Pathria2011StatMech}. In contrast, METTS provides finite-temperature thermodynamic observables through statistical sampling \cite{METTS-PhysRevLett.102.190601}. All simulation details are given in the Supplemental Material~\cite{SM}, Sec.~S1. 

\subsection{Entropy landscape and figures of merit} \label{sec:Thermo}

The inverse magnetocaloric effect arises from the redistribution of magnetic entropy under an applied magnetic field. Near a field-induced quantum critical point, the enhanced low-energy excitations can increase the entropy at a fixed temperature; an adiabatic increase in field can therefore lower the temperature to conserve entropy. To characterize this response, we construct the entropy surface $S(T,B)$ for different anisotropy ratios $D/J$ from the magnetic specific heat $C_B(T,B)$ obtained using DMRG and METTS calculations,

\begin{equation}
  S(T,B)=\int_0^T\frac{C_B(T',B)}{T'}\,dT' ,
  \label{eq:entropy}
\end{equation}

with $S(T\to0)=0$ as the reference, except in the Haldane phase, where the edge states of the open chain leave a residual entropy. 

\begin{figure}[t]
    \centering
    \includegraphics[width=\columnwidth]{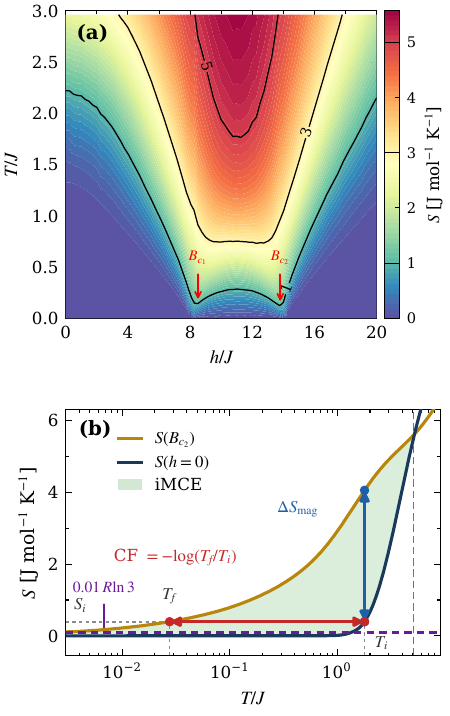}
    \caption{Entropy landscape of the spin-1 chain and construction of the two figures of merit. (a)~Entropy $S(T,B)$ for $D/J=10$, shown in color as a function of temperature and field. Black lines are contours of constant entropy, corresponding to adiabatic (isentropic) trajectories. The map divides into three regions, separated by the field-induced critical points $B_{c_1}$ and $B_{c_2}$: starting at $B=0$ and adiabatically increasing the field to either one reduces the temperature, which is the inverse magnetocaloric effect. (b)~Construction of the two figures of merit from the same data. The isothermal entropy change $\Delta S_{\mathrm{mag}}$ (blue) is the vertical separation of $S(h=0)$ and $S(B_{c_2})$ at the operating temperature $T_i$. The cooling factor $\mathrm{CF}$ (red) follows the isentrope $S=S_i$ from $T_i$ at zero field to $T_f$ at $B_{c_2}$. The shaded region is the range of inverse magnetocaloric effect, where $S(B_{c_2})>S(h=0)$; the dashed vertical line marks its upper end. The horizontal dashed line is the entropy threshold $0.01\,R\ln3$, below which $T_f$ is not resolved for $N=60$ chain.}
    \label{fig:landscape}
\end{figure}

Figure~\ref{fig:landscape}(a) shows the resulting entropy landscape for $D/J=10$. The black isentropic contours bend toward lower temperatures near the two field-induced critical fields, $B_{c_1}$ and $B_{c_2}$, where the upper critical field agrees with the saturation-field relation $g\mu_B B_{c_2}=D+4J$ \cite{PhysRevB.70.184408} [SM~\cite{SM}, Sec.~S1].


For $B<B_{c_1}$, the single-ion anisotropy favors the $S_i^z=0$ state, while excitations involving $S_i^z=+1$ have a finite energy gap that decreases with increasing magnetic field. Between $B_{c_1}$ and $B_{c_2}$, the population of $S_i^z=+1$ states in the ground state increases with the magnetic field. The resulting partially magnetized states admit low-energy spin excitations, and the entropy therefore remains finite down to low temperatures. Above $B_{c_2}$, the system becomes fully polarized, and the excitation gap increases with the field. These changes in the low-energy excitation spectrum explain why the isentropic contours extend toward $T=0$ near the two critical fields.

For a consistent comparison across anisotropies, we focus below on an adiabatic magnetization protocol from $B=0$ to $B=B_{c_2}$, while noting that cooling can also occur near $B_{c_1}$.

We quantify the cooling performance with two complementary figures of merit, illustrated in Fig.~\ref{fig:landscape}(b). The first is the isothermal magnetic entropy change at an initial temperature $T_i$ \cite{KITANOVSKI20063, ROMEROGOMEZ201374},

\begin{equation}
  \Delta S_{\mathrm{mag}}(T_i) = S(T_i,B_{c_2})-S(T_i,0),
  \label{eq:delta_s}
\end{equation}

which measures the entropy gained upon magnetization at fixed temperature.

The second is the dimensionless cooling factor, defined along an isentrope satisfying $S(T_i,0)=S(T_f,B_{c_2})\equiv S_i$,
\begin{equation}
  \mathrm{CF}=-\log\left(\frac{T_f}{T_i}\right),
  \label{eq:logTf}
\end{equation}
where $T_f$ is the final temperature at $B_{c_2}$.
This factor quantifies the relative temperature reduction and remains informative even when $T_f\ll T_i$.

For the inverse magnetocaloric effect under this protocol, increasing the field must reduce the temperature, which requires $S(T,B_{c_2})>S(T,0)$ over the operating range. 
In our numerical analysis, we further restrict the initial entropy to 

\begin{equation}
  S_i>0.01R\ln 3,
  \label{eq:entropy_threshold}
\end{equation}
to ensure that the final temperature $T_f$ can be reliably
determined. In the Haldane phase, the entropy
contribution from edge states should be distinguished from
the bulk contribution. Finite-size effects and numerical convergence are discussed in the Supplemental Material~\cite{SM}, Sec.~S1.



\subsection{Magnetocaloric response}
\label{sec:Results-FOM}

\begin{figure*}[t]
    \centering
    \includegraphics[width=\linewidth]{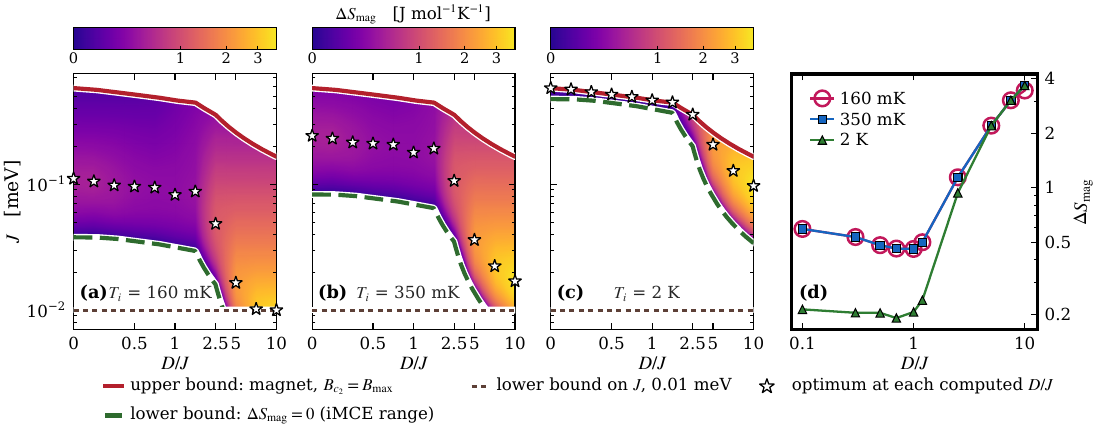}
   \caption{Isothermal entropy change $\Delta S_{\mathrm{mag}}$ over the $(D/J,J)$ plane at the three starting temperatures (a)~$T_i=160$~mK, (b)~$350$~mK and (c)~$2$~K. Stars mark the coupling that maximizes $\Delta S_{\mathrm{mag}}$ at each computed $D/J$. (d)~The optimal response at each anisotropy ratio, taken from the starred points of (a)--(c), for the three starting temperatures.}
    \label{fig:Jmap-dS}
\end{figure*}

\begin{figure*}[t]
    \centering
    \includegraphics[width=\linewidth]{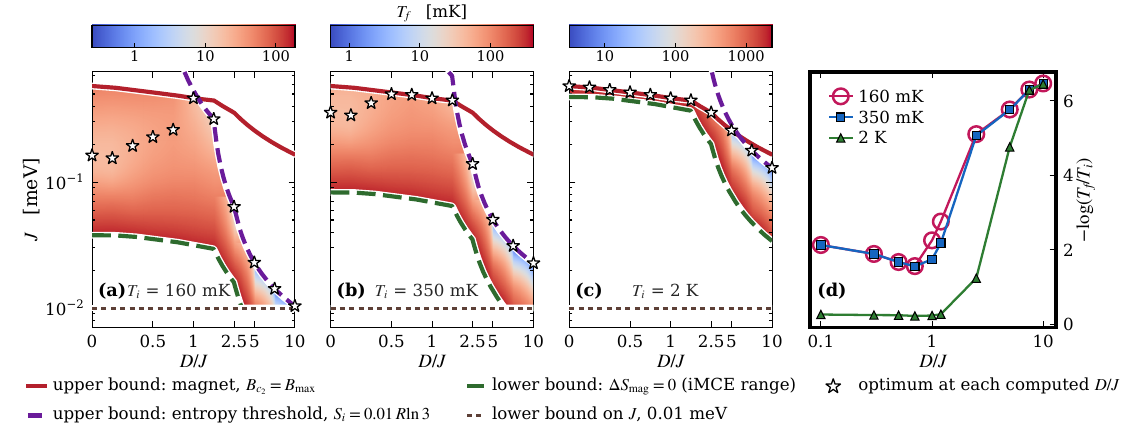}
    \caption{Minimum attainable temperature $T_f$ over the same plane and at the same starting temperatures as Fig.~\ref{fig:Jmap-dS}, in panels (a)--(c), with the entropy threshold applying to this criterion only. Stars mark the coupling that minimizes $T_f$ at each computed $D/J$. (d)~The largest cooling factor $\mathrm{CF}$ attained at those optima.}
    \label{fig:Jmap-Tmin}
\end{figure*}

Figures~\ref{fig:Jmap-dS}(a)--(c) and~\ref{fig:Jmap-Tmin}(a)--(c) show the isothermal magnetic entropy change $\Delta S_{\mathrm{mag}}$ and the minimum attainable final temperature $T_f$ across the $(D/J, J)$ parameter space for initial temperatures $T_i = 160$~mK, 350~mK, and 2~K.

For realistic inverse magnetocaloric applications, the accessible region of this parameter space is restricted by both material properties and experimental conditions. We impose a lower bound on $J$ based on the weakest exchange interaction reported for this family of compounds, $J\sim0.01$~meV~\cite{PhysRevB.70.184408}, and require that the initial temperature lies within the inverse magnetocaloric regime. The upper bound on $J$ is determined by requiring that $B_{c_2}$ does not exceed the maximum available magnetic field, which we take to be $B_{\max}=20$~T. These constraints yield
\begin{equation}
  \max\!\left[\frac{k_B T_i^{\mathrm{real}}}{T_{\mathrm{cross}}},
  \,0.01~\mathrm{meV}\right]
  \le J \le
  \frac{B_{\max}g\mu_B}{D/J+4},
  \label{eq:window}
\end{equation}
where $T_{\mathrm{cross}}$ is the dimensionless temperature at which the two entropy curves intersect. In the Haldane phase, a second crossing due to edge states imposes an additional upper bound on $J$ [Supplemental Material~\cite{SM}, Sec.~S2].

%
%

In Fig.~\ref{fig:Jmap-dS}(a), at $T_i=160$~mK, the strongest response of the isothermal magnetic entropy change $\Delta S_{\mathrm{mag}}$ sits in the lower right of the panel, at large $D/J$ and small $J$, with the optimum at $D/J=10$ lying at $J=0.010$~meV. Raising the starting temperature preserves the preference for strong anisotropy but shifts the favorable region toward larger coupling: at $2$~K [Fig.~\ref{fig:Jmap-dS}(c)] the optimum at the same ratio has moved to $J=0.097$~meV, an order of magnitude higher, since a warmer operating point requires a correspondingly larger energy scale to reach the same place on the entropy curves.

The minimum attainable temperature $T_f$ in Fig.~\ref{fig:Jmap-Tmin} follows the same pattern, with the best values in the lower right of the plane as well, and shows that the millikelvin regime is reached throughout it: at $D/J=10$ the chain ends at $3.2$~mK from $2$~K and at $0.25$~mK from $160$~mK.
The two criteria are therefore optimized by nearly the same parameters: at $D/J=10$ and $T_i=160$~mK the coupling that minimizes $T_f$ is $J=0.0104$~meV against $0.0100$~meV for the entropy change. 

Figures~\ref{fig:Jmap-dS}(d) and~\ref{fig:Jmap-Tmin}(d) give the best values attainable at each anisotropy ratio, the largest $\Delta S_{\mathrm{mag}}$ and CF, obtained by optimizing over the admissible couplings. These ideal limits isolate the anisotropy dependence, whcih is not monotonic: both criteria fall to a minimum near $D/J\approx0.7$--$1.0$, close to the field-free transition between the Haldane and large-$D$ phases at $D_c/J\simeq0.97$.


In the Haldane phase, the zero-field excitation gap $\Delta(D)$ decreases as $D$ increases toward $D_c$. For small $D$, the finite gap strongly suppresses the zero-field entropy $S(0,T)$ at low temperatures, whereas near the critical field $B_{c_2}$ the gap closes and the low-temperature entropy is less strongly suppressed. As $D$ approaches $D_c$, the zero-field gap closes progressively, so the entropy curves at $h=0$ and $B_{c_2}$ become closer, which reduces the isothermal entropy change $\Delta S_{\mathrm{mag}}$. The same applies to the cooling factor: as the zero-field gap closes, $S_i$ at a given $T_i$ is larger, and matching it on the $B_{c_2}$ curve requires a higher $T_f$, so $\mathrm{CF}$ falls as well [SM~\cite{SM}, Fig.~S4, $D/J=1$].

Beyond $D_c$ the trend reverses: the gap grows with $D$, so $S(0,T)$ is increasingly suppressed while the entropy at $B_{c_2}$ is not, and the two curves separate. Both criteria rise as a result, reaching their largest values at $D/J=10$. The separation does not grow indefinitely, and at larger ratios the entropy change saturates at the two-level limit $R\ln2$ [SM~\cite{SM}, Sec.~S5].

The three starting temperatures differ little in this respect. The two lower ones give nearly identical curves, since the admissible couplings reach the same optimal $T_i/J$ at both, so a lower starting temperature yields a proportionally lower final temperature rather than a larger relative reduction [SM~\cite{SM}, Fig.~S3].

These results indicate that strong easy-plane anisotropy and weak exchange interactions favor efficient magnetic refrigeration. We next compare the cooling performance of the spin-1 chain with that of established magnetic refrigerants.

\subsection{Comparison with established refrigerants}
\label{sec:REAL-MATERIALS}

\begin{figure}[th!]
    \centering
    \includegraphics[width=\columnwidth]{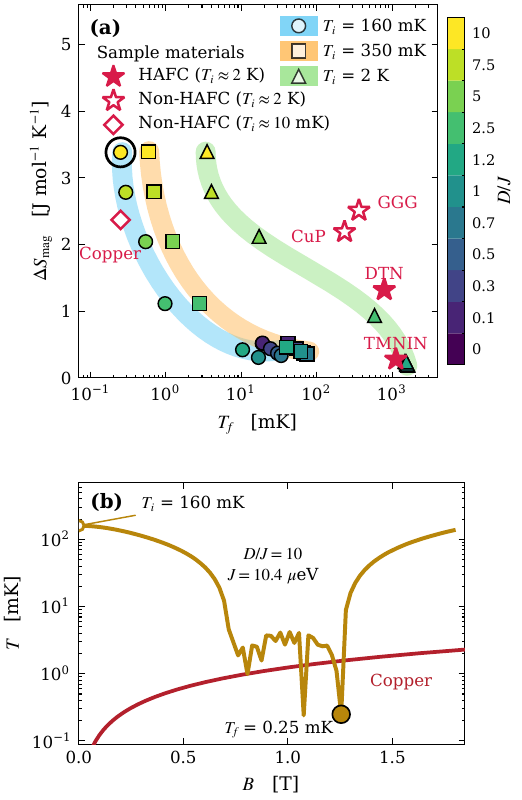}
    \caption{Magnetocaloric performance of the spin-1 chain relative to established refrigerants. (a) Comparison between the spin-1 chain and measured refrigerants. For each anisotropy ratio, the magnetic entropy change
    is evaluated at the exchange coupling that minimizes $T_f$. Symbols give the starting operating temperature,   $T_i=160$~mK (circles), $350$~mK (squares) and $2$~K (triangles), and their color gives $D/J$. A refrigerant's performance improves toward the upper left. Open diamonds and open stars represent measured refrigerants from outside the spin-1 chain family, copper \cite{Pobell2007}, GGG \cite{GGGsubstituted2026} and CuP \cite{Wolf2011, iMCE-PhysRevResearch.3.033094}; filled stars are the two measured spin-1 chain compounds, TMNIN and DTN, for $T_i=2$~K \cite{iMCE-PhysRevResearch.3.033094}. (b) The gold curve shows the adiabatic trajectory of the circled point in upper left of panel (a), with $D/J=10$ at $T_i=160$~mK. Adiabatic trajectory for copper \cite{Pobell2007}, whose entropy depends on the field only through $B/T$, is shown in dark red for reference. The chain cools at the critical fields, reaching $T_f=0.25$~mK at $B_{c_2}=1.26$~T, the same final temperature copper attains, but here in a finite field rather than at the end of a demagnetization to near zero. The structure between the two critical fields reflects the finite chain and is discussed in the Supplemental Material~\cite{SM}, Sec.~S1.}
    \label{fig:comparison}
\end{figure}

Figure~\ref{fig:comparison} shows both quantities evaluated at the exchange coupling that minimizes $T_f$.
For comparison, we include two spin-1 chain compounds exhibiting the inverse magnetocaloric effect, TMNIN and DTN~\cite{iMCE-PhysRevResearch.3.033094}, as well as other established refrigerants, including copper~\cite{Pobell2007}, GGG~\cite{GGGsubstituted2026}, and CuP~\cite{Wolf2011,iMCE-PhysRevResearch.3.033094}.
The upper-left region of the figure corresponds to better cooling performance, characterized by a larger magnetic entropy change and a lower final temperature.


At $T_i=2$~K, the spin-1 chain achieves both a larger magnetic entropy change and a lower final temperature than CuP for $D/J\geq5$ and GGG for $D/J\geq7.5$. 
Lowering the initial temperature further improves the cooling performance. At $D/J=10$, the chain reaches final temperatures of $3.2$, $0.56$, and $0.25$~mK for initial temperatures of $2$~K, $350$~mK, and $160$~mK, respectively, with a magnetic entropy change of $3.4$~J\,mol$^{-1}$\,K$^{-1}$ in all three cases. Minimizing $T_f$ rather than maximizing $\Delta S_{\mathrm{mag}}$ leads to only a small reduction in the magnetic entropy change, retaining $98\%$ and $92\%$ of its maximum value at $T_i=160$~mK and $350$~mK, respectively.


Figure~\ref{fig:comparison}(b) compares the isentropic
trajectories of the spin-1 chain and copper, for which
nuclear demagnetization is an established approach to
sub-millikelvin refrigeration. Starting from an initial
temperature of $10$~mK and a magnetic field of $14$~T,
copper reaches $0.25$~mK upon reducing the field to a few
tenths of a tesla, with a magnetic entropy change of
$2.4$~J\,mol$^{-1}$\,K$^{-1}$~\cite{Pobell2007}.
In contrast, the spin-1 chain at $D/J=10$ reaches the same
final temperature from a substantially higher initial
temperature of $160$~mK at a final magnetic field of $1.3$~T,
with a larger magnetic entropy change of
$3.4$~J\,mol$^{-1}$\,K$^{-1}$.



Among the spin-1 chain compounds, TMNIN and DTN are located in the lower-right region of Fig.~\ref{fig:comparison}(a).
The reported results at $T_i=2$~K
\cite{iMCE-PhysRevResearch.3.033094} follow the same trend
observed in our calculations: a larger $D/J$ is associated
with a larger magnetic entropy change and a lower final
temperature. Note that the reported results correspond to
adiabatic magnetization from $0$ to $B_{c_1}$, rather than
from $0$ to $B_{c_2}$ as considered in this work.

The parameter regime identified here is experimentally accessible. The recently developed ``in-cell'' magnetic refrigeration technique \cite{CopperPowder} offers a promising platform for experimental verification of this work, as it operates over the entire temperature range of interest and employs field-independent thermometry.





\section{Conclusions} \label{sec:Conclusions}
 
In this work, we have systematically investigated the magnetocaloric response of the spin-1 Heisenberg antiferromagnetic chain with easy-plane single-ion anisotropy using DMRG and METTS. We consider two figures of merit: the isothermal entropy change, which characterizes the cooling capacity, and the cooling factor $\mathrm{CF}$, which quantifies the relative temperature reduction. Both quantities are suppressed near the zero-field quantum phase transition between the Haldane and large-$D$ phases and increase significantly within the large-$D$ phase. Our results identify strong easy-plane anisotropy as favorable for magnetic refrigeration. For a given initial temperature, the accessible range of exchange couplings is constrained by material properties and experimental conditions. Within this range, the exchange couplings that maximize the magnetic entropy change and minimize the final temperature are close to each other, allowing both quantities to be optimized simultaneously to a good approximation.



For the three initial temperatures considered, the accessible exchange couplings range from $0.01$ to $0.58$~meV ($0.12$ to $6.7$~K), with corresponding saturation fields ranging from approximately $1$~T to $B_{\max}$. Lower initial temperatures favor weaker exchange couplings and consequently lower saturation fields. Starting from $160$~mK, the spin-1 chain reaches the sub-millikelvin regime across the large-$D$ phase. At $D/J=10$, the chain achieves the same final temperature as copper nuclear demagnetization from an initial temperature sixteen times higher, while reaching this temperature at a finite magnetic field. We hope that this study will guide the search for and design of quantum-critical magnetic refrigerants within this family of materials.



\begin{acknowledgments}
DMRG and METTS calculations were performed using the ITensor library \cite{ITensor}, and were carried out on the HiPerGator supercomputer at University of Florida Research Computing. The theoretical and computational work by A.G.D., S.L. and C.J. was supported by the Center for Molecular Magnetic Quantum Materials, an Energy Frontier Research Center funded by the U.S. Department of Energy, Office of Science, Basic Energy Sciences, under Award No.\ DE-SC0019330. The National High Magnetic Field Laboratory is supported by the National Science Foundation under DMR-2128556 and the State of Florida; this work was partially supported by the MagLab User Collaboration Grants Program (UCGP). The authors used ChatGPT (OpenAI, GPT-6.2) to assist with language editing of the manuscript. All revisions
were reviewed and approved by the authors.
\end{acknowledgments}



\bibliography{main}

\end{document}